\documentclass[aps,twocolumn,preprintnumbers,superscriptaddress,prl]{revtex4-2}
\usepackage{graphicx}
\usepackage{amsmath}
\usepackage{amssymb}
\usepackage{bm}
\usepackage{color}
\usepackage{float}
    
\begin{document}

\title{Geometry-invariant flat-top modes in photonic Dirac cavities}

\author{Bofeng Zhu}

\affiliation{National Key Laboratory of Microwave Photonics, College of Electronic and Information Engineering, \\
Nanjing University of Aeronautics and Astronautics, Nanjing 211106, China},\\

\affiliation{School of Electrical and Electronic Engineering, \\
Nanyang Technological University, Singapore 637371, Singapore}

\affiliation{Centre for Disruptive Photonic Technologies, Nanyang Technological University, Singapore 637371, Singapore}

\author{Qiang Wang}

\affiliation{School of Physics, Nanjing University, Nanjing 210093, China}
  
\author{Yu Luo}

\email{yu.luo@nuaa.edu.cn}

\affiliation{National Key Laboratory of Microwave Photonics, College of Electronic and Information Engineering, \\
Nanjing University of Aeronautics and Astronautics, Nanjing 211106, China}

\author{Qi Jie Wang}

\email{qjwang@ntu.edu.sg}

\affiliation{School of Electrical and Electronic Engineering, \\
Nanyang Technological University, Singapore 637371, Singapore}
  
\affiliation{Centre for Disruptive Photonic Technologies, Nanyang Technological University, Singapore 637371, Singapore}

\author{Y.~D.~Chong}

\email{yidong@ntu.edu.sg}

\affiliation{Division of Physics and Applied Physics, School of Physical and Mathematical Sciences,\\
Nanyang Technological University, Singapore 637371, Singapore}

\affiliation{Centre for Disruptive Photonic Technologies, Nanyang Technological University, Singapore 637371, Singapore}

\begin{abstract}
Cavity modes with strictly uniform or ``flat-top'' envelopes are desirable for photonic crystal lasers and related devices, but scalar envelope theory inherently obstructs their formation in homogeneous closed cavities.  There have been several recent schemes aiming to overcome this limitation, but the resulting flat-top modes have been closely tied to specific geometries. Here, we show how to construct flat-top modes in arbitrarily shaped two-dimensional photonic crystal cavities surrounded by band-gap media.  Using a four-band Dirac envelope equation with independent mass terms, we formulate a local boundary condition for a constant interior spinor envelope, which can be met by a tailored three-component mass texture in the cladding.  Continuum calculations and full-wave simulations confirm near-uniform modes in freeform and/or multiply-bounded cavities.  The decay envelope in the cladding can also be customized, such as switching between exponential and power law decay while keeping the gap fixed.  This scheme may have applications in the design of novel large-area surface-emitting lasers and integrated photonic devices.
\end{abstract}

\maketitle

An optical cavity hosts discrete modes whose characteristics are strongly determined by its geometry \cite{Vahala2003, Altug2004}.  The mode profiles typically take the form of complicated interference patterns, which is undesirable in many applications; in a laser, for example, the non-uniformity of the primary lasing mode induces spatial hole-burning (i.e., inhomogeneous gain saturation in the laser cavity), which helps give rise to unwanted secondary modes \cite{Ge2010, Ge2014, Zhang2018, Zhu2026_review}.  Thus, for a large-area photonic crystal surface-emitting laser (PCSEL), in which the laser cavity is formed by an entire photonic crystal (PhC) slab, it is important to reduce the variations of the in-plane coarse-grained field envelope.  One well-established strategy is to utilize band-edge states at $\Gamma$, the center of the two-dimensional (2D) Brillouin zone; together with open lateral boundaries and gain guiding, this helps suppress nodes in the field envelope \cite{Hirose2014,Noda2023}.  However, making the PhC mode truly uniform (a ``flat-top'' mode) poses a significant challenge, especially if the cavity region has a closed boundary (e.g., a bounding reflector or band-gap medium)  \cite{Contractor2022, Li2026_HOTI_flat, Li2026Gauge_NC, Zhou2026_LSA}.

To conceptualize the problem, consider a 2D PhC with a nondegenerate quadratic band edge, comprising a cavity region bounded by an exterior band-gap medium.  Using the band-edge states, one can formulate a Hermitian effective-mass theory featuring a scalar envelope $f(\mathbf{r})$ \cite{Istrate2002,Altug2004}; outside the cavity, $f$ decays toward infinity, and at the boundary both $f$ and its normal flux are continuous.  If the parameters in the cavity are homogeneous, the exterior medium is gapped throughout, and the cavity boundary is sufficiently regular, one can show via Green's first identity that the only solution that is constant in the cavity is the trivial one, $f=0$ \cite{SM}.

This points toward two broad approaches to realizing bounded flat-top PhC modes.  The first is to apply spatial modulations to the cavity or the vicinity of the boundary.  Two recent works have explored forming flat-top envelopes from quadratic band-edge states in separable rectangular geometries, by tailoring the reflection phases from each pair of boundaries \cite{Li2026Gauge_NC,  Zhou2026_LSA}.  The second approach is to leave the regime of validity of the scalar envelope equations.  In particular, multiple bands can form spinor-valued envelopes, which obey first-order Dirac-type equations \cite{Huang2011Dirac, Sakoda2012, Moitra2013Realization, Chua2014, Li2021_review}; such photonic Dirac states have been extensively explored recently, and Contractor \textit{et al.}~have developed a PCSEL with a fundamental lasing mode based on a Dirac point at $\Gamma$, with an open hexagonal boundary \cite{Contractor2022}.  Subsequently, Li \textit{et al.}~\cite{Li2026_HOTI_flat} have shown that in a PhC described by a Dirac envelope equation with two independent mass terms (a Jackiw--Rossi effective theory \cite{Jackiw1981}), the two mass functions can be tailored to produce a flat-top mode in a rectangular region.  In each of these works, the flat-top mode has been closely tied to a specific cavity shape, which raises an intriguing question: can a flat envelope be formed for any cavity shape, not relying on separable geometry or other symmetries?

\begin{figure*}
  \centering
  \includegraphics[width=1\textwidth]{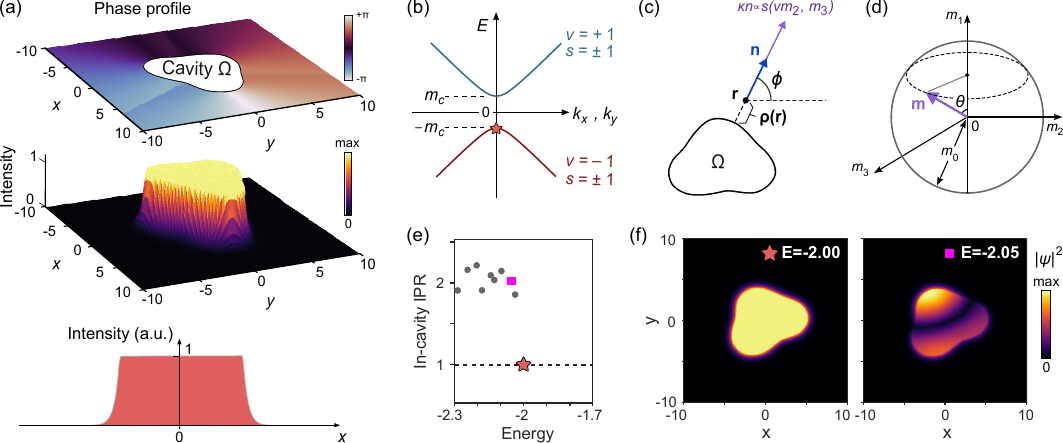}
  \caption{Flat-top cavity mode in a 2D four-band Dirac model.  (a) Schematic of a homogeneous freeform cavity $\Omega$, and a phase plot of $\mathrm{arg}(m_2+im_3)$ for the Dirac mass texture outside (top); intensity profile for a flat-top mode, which is uniform in $\Omega$ and decays evanescently outside (center); cross-sectional plot of mode intensity versus $x$ at $y = 0$ (bottom).  (b) Dirac spectrum in the cavity, where $m_1 = m_c$ and $m_2 = m_3 = D = 0$.  The flat-top mode shown in this figure lies at $E = -m_c$ (red star).  (c) Definitions of $\rho(\mathbf{r})$ and the outward-normal angle \(\phi\), which determine the mass texture for a decay profile $\exp[-\kappa \rho(\mathbf{r})]$, for $\nu = -1$ and $s = 1$.  (d) Dirac mass vector $\mathbf{m}=(m_1,m_2,m_3)$, with polar angle $\theta$ relative to the $m_1$ axis. (e) In-cavity inverse participation ratio (IPR) versus energy for the cavity modes, calculated for the continuum Dirac theory via the finite element method (FEM).  The mode at $E = -2$, with IPR of unity, is the flat-top-mode (red star).  (f) Intensity distributions, calculated by FEM, for the flat top mode at $E = -2$ (left), and another mode at $E = -2.05$ corresponding to the purple square in (e) (right).  In (a) and (e)--(f), the parameters are $\nu=-1$, $s=1$, $m_c=2$, $m_{\textrm{ext}}=3$, $\theta=\pi/2$, and $D_{\mathrm{ext}}=-2$. }
  \label{fig:schematic_DFT}
\end{figure*}

In this paper, we address the problem of creating flat-top modes for arbitrarily-shaped 2D cavities, using a four-band Dirac equation with three independent mass terms---a generalization of the Jackiw--Rossi model \cite{Jackiw1981} without chiral symmetry.  Aside from the aforementioned work of Li \textit{et al.}~\cite{Li2026_HOTI_flat}, previous photonic realizations of Jackiw--Rossi models (with two-component masses) have mostly dealt with creating localized modes on mass vortices or interfaces \cite{Gao2020_DV, Wu2021, Zhong2026, Kiriushechkina2023, Vakulenko2023, Chua2025, Chen2023_masscavity}.  Here, we derive local spinor-matching conditions for a flat-top mode in an arbitarily shaped cavity, with homogeneous PhC parameters inside the cavity.  The conditions can be satisfied by tailoring the mass texture in the cladding, and for the general problem this necessitates dropping chiral symmetry to access three tunable masses.  We demonstrate the scheme's validity using continuum Dirac calculations, followed by full-wave simulations of a PhC with tailored geometric modulations.  The latter achieves near-uniform mode envelopes in freeform cavities, including ribbon geometries with both inner and outer boundaries. The cladding mass texture further allows the exterior decay tail to be tuned from exponential to algebraic while preserving the flat-top interior. The proposed flexible design route to flat-top PhC modes has potential applications in novel PCSELs and other integrated photonic devices.

We begin with a 2D Jackiw--Rossi-type Hamiltonian \cite{Jackiw1981}, acting on four-component spinor fields \cite{Gao2020_DV}:
\begin{multline} \label{full_Ham}
H = -i(\sigma_x \partial_x + \sigma_z \partial_y) \tau_z + m_1(\textbf{r}) \tau_x 
\\ + m_2(\textbf{r}) \tau_y + m_3(\textbf{r})\sigma_y \tau_z + D(\textbf{r}) \mathbf{I}_4.
\end{multline}
The matrices $\tau_x$, $\tau_y$, and $\sigma_y\tau_z$ mutually anticommute, and there are three mass parameters $\mathbf{m} = (m_1, m_2, m_3)$.  The scalar $D(\mathbf r)$ shifts the spectrum, and is assumed constant within the cavity and cladding.  Let $\Omega$ be a bounded cavity region with homogeneous parameters $m_1 = m_c$, $m_2 = m_3 = D = 0$.  For $\mathbf{r} \in \Omega$, the band-edge eigenvalues and eigenfunctions are
\begin{equation}\label{interior_solution}
  E_{\nu}=\nu m_c, \;\;\;
  \Psi^{c}_{s\nu}(\textbf{r}) = A \vert s \rangle \vert \nu \rangle,
\end{equation}
where $\nu = \pm$ denotes upper/lower band edges, $s=\pm1$ labels the two degenerate sub-bands, such that $\sigma_x|s\rangle = s|s\rangle$ and $\tau_x|\nu\rangle=\nu|\nu\rangle$.  Within $\Omega$, this solution is spatially uniform, with complex amplitude $A$.  We aim to construct a flat-top mode by matching this interior solution to a decaying exterior solution formed by tailoring the exterior mass functions [Fig.~\ref{fig:schematic_DFT}(a)--(b)].  At the cavity boundary $\partial \Omega$, the spinor field must be continuous, but there is no constraint on its derivative as Eq.~\eqref{full_Ham} is first-order.

Outside the cavity, let us take a fixed-spinor ansatz $\Psi^{\mathrm{ext}}_{s\nu}(\mathbf{r}) = A\exp[-\Lambda(\mathbf{r})] |s\rangle|\nu\rangle$, such that $\Lambda(\mathbf{r})$ vanishes along $\partial \Omega$ to ensure continuity, and its real part grows with distance from the cavity sufficiently rapidly to ensure normalizability.  Upon applying Eq.~\eqref{full_Ham}, we obtain
\begin{multline}
  (D+\nu m_1) |s\rangle|\nu\rangle
  + i \left(s\partial_x\Lambda - \nu m_2\right) |s\rangle|-\nu\rangle\\
  + i \left(\partial_y\Lambda - s m_3\right) |-s\rangle|-\nu\rangle =
  E_\nu |s\rangle|\nu\rangle.
\end{multline}
Projecting with $\langle s'|\langle \nu'|$ yields
\begin{equation}\label{eq:exterior}
  D=E_\nu-\nu m_1,\;\;
  \nabla\Lambda = s \begin{pmatrix}\nu m_2\\ m_3
  \end{pmatrix}, \;\;\;
  \mathbf{r} \notin \Omega.  
\end{equation}
This supplies a prescription for $\{D, \mathbf{m}(\mathbf{r})\}$ to match an in-cavity band-edge mode to $\Lambda(\mathbf{r})$.  As it relies on local matching conditions, the cavity is not limited to a specific shape.  For details, see the Supplemental Materials \cite{SM}.

As an example, consider $\Lambda(\mathbf{r}) = \kappa \rho(\mathbf{r})$, where $\rho(\mathbf{r})$ is the shortest distance from $\mathbf{r}$ to $\partial\Omega$ [Fig.~\ref{fig:schematic_DFT}(c)], which produces exponential decay away from the cavity.  If $\partial\Omega$ is sufficiently smooth and convex, then $\rho(\mathbf{r})$ is differentiable in the exterior and $\nabla\rho \equiv (\cos\phi,\sin\phi)$ is an outward-pointing unit vector.  Then we can parameterize $\mathbf{m}$ by
\begin{equation} \label{eq:masstexture}
  \mathbf{m} = m_{\textrm{ext}}
  \begin{pmatrix}
    \cos\theta \\
    \nu s \sin\theta\cos\phi \\ s \sin\theta \sin\phi
  \end{pmatrix},
\end{equation}
where $\theta\in[0,\pi]$ is the polar angle relative to the $m_1$ axis [Fig.~\ref{fig:schematic_DFT}(d)].  The second equation in Eq.~\eqref{eq:exterior} now gives
\begin{equation}\label{eq:matching_conditions}
  \kappa=m_0\sin\theta.
\end{equation}
For fixed $m_0$, choosing $\theta=\pi/2$ gives the strongest decay and confines $\mathbf{m}$ to the $(m_2,m_3)$ plane.  Note that the third mass term $m_3$ is needed.  In one dimension, a similar construction can create a flat-top mode in a two-mass Dirac model (see Supplemental Materials \cite{SM}).

%% The target energy $E_\nu$ lies within the local exterior gap, because $|E_\nu-D|=m_0|\cos\theta|<m_0$.

\begin{figure}
  \centering
  \includegraphics[width=0.48\textwidth]{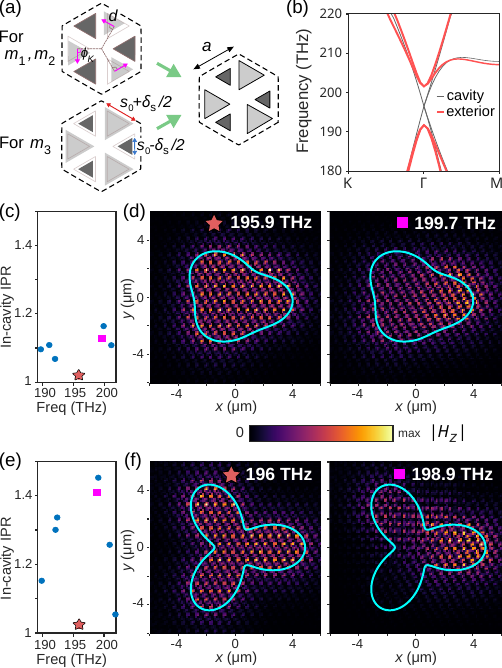}
  \caption{Photonic-crystal realization of flat-top Dirac modes. (a) Hexagonal supercell comprising six triangular air holes divided into two $C_3$-symmetric groups.  The relative hole displacements of amplitude $d$ and angle $\phi_K$, and opposite triangle-side detunings of $\delta_s$, map to the continuum Dirac theory's $\{m_1, m_2, m_3\}$ parameters.  (b) Calculated photonic bandstructures for the gapless interior (gray) and the gapped exterior at a representative point (red).  The former's Dirac point lies at 196.5~THz. (c) Coarse-grained in-cavity IPR versus eigenfrequency and corresponding magnetic-field-intensity profiles for a smooth freeform cavity.  (d) Field profiles for the flat-top mode (left) and a representative non-flat-top mode (right), respectively corresponding to the red star and purple square in the previous subplot.  Cyan curves mark the cavity boundaries.  (e)--(f) The same for a three-lobed cavity.  The PhC parameters are stated in the text.}
  \label{fig:PhC_real}
\end{figure}

%The exterior modulation follows (d=d_0|\cos\phi_n|) and (\delta s=\delta s_0\sin\phi_n), for ((\nu,s)=(-1,+1)) and (\theta=\pi/2). Both cavities have characteristic radius (R_0=15a/\sqrt3); the three-lobed boundary is (R(\varphi)=R_0[1+0.54\cos(3\varphi)]

To verify this scheme, we use the finite element method (FEM) to find the modes of an exemplary cavity with an asymmetric curved boundary [Fig.~\ref{fig:schematic_DFT}(a)].  For details about the FEM simulations, see the Supplemental Materials \cite{SM}.  We choose $m_c = 2$ inside the cavity, and target $\nu = -1$ (lower band edge) and $s = 1$; outside the cavity, we derive the mass texture from Eq.~\eqref{eq:masstexture} with fixed $m_{\textrm{ext}} = 3$ and $\theta = \pi/2$.  To benchmark the mode uniformity, Fig.~\ref{fig:schematic_DFT}(e) plots the area-normalized inverse participation ratio (IPR) versus energy for the modes nearest to $E_{-1} = -2$.  The area-normalized IPR is a measure of localization defined as $A_{c} \int_{c} |\psi|^4 d^2r / (\int_{c} |\psi|^2 d^2r)^2$ \cite{Thouless1974}, with the integrals taken over the cavity region of area $A_c$.  We find that a single mode at $E_{-1}$ has IPR of unity (i.e., uniform intensity within the cavity), with all other modes having IPR larger than unity.  In Fig.~\ref{fig:schematic_DFT}(f), we plot the intensity profiles for the mode at $E_{-1}$ (left) and another representative mode (right), verifying that the former is indeed uniform in $\Omega$.  Aside from the intensity, the flat-top mode's individual wavefunction components, including phases, are also uniform in $\Omega$.

We now show that the continuum Dirac theory can be used to design a PhC with a flat-top mode.  We utilize a PhC with a hexagonal supercell composed of six triangular air holes in a dielectric background of refractive index 3.4, with lattice constant $a = 365$~nm [Fig.~\ref{fig:PhC_real}(a)], operating in the transverse electric (TE) polarization. Each supercell has two $\mathcal{C}_3$-symmetric sets of three triangles (drawn in light/dark gray in the figure).  When the two sets have identical geometries, the bandstructure has two Dirac points overlaid on $\Gamma$ \cite{Barik2016}. The Dirac masses $m_1$ and $m_2$ are introduced by Kekul\'e-type modulation, displacing one set of triangles with amplitude $d$ and angle $\phi_K$, which couples the Dirac points and opens a gap at $\Gamma$ \cite{Gao2020_DV}. The Dirac mass $m_3$ is introduced by perturbing the triangle side lengths from $s_0$ to $s_0 \pm \delta s$. For details of how these structural parameters map to the effective theory, see the Supplemental Materials \cite{SM}.

For this demonstration, we simplify the flat-top mode setup by making the cavity region unmodulated and gapless ($m_c=0$), with $D = 0$.  Thus, $m_1 = 0$ everywhere, and the continuum Hamiltonian obeys chiral symmetry $\{\tau_x,H\}=0$.  In the cavity, we take $s_{0}=0.550a$, which leads to a Dirac point at $\omega_D = 196.5\,\textrm{THz}$, as shown in Fig.~\ref{fig:PhC_real}(b).  In the exterior cladding, we set $s_{0}=0.544a$ and adopt the simple mass texturing scheme of Eq.~\eqref{eq:masstexture} with $\nu=-1$, $s=+1$, and $\theta=\pi/2$.  This gives $m_2 + im_3 =- m_0 e^{-i\phi}$, which has unit winding around the cavity; that implies the existence of an unpaired Jackiw--Rossi mode at $E = 0$ \cite{Jackiw1981}, which also turns out to be the desired flat-top mode \cite{SM}.  The maximum structural parameters modulations in the exterior are $d_0 = 0.066a$ and $\delta s_0=0.16a$.

In Fig.~\ref{fig:PhC_real}(c,e), we plot the in-cavity IPRs (calculated by coarse-graining the field intensities over each supercell) for the modes of a freeform cavity and a three-lobed cavity, respectively.  In each case, there is a single mode near $\omega_D$ with near-unity IPR (i.e., near-uniformity of the field envelope within the cavity), while all the other modes are significantly non-uniform.  The intensity plots of Fig.~\ref{fig:PhC_real}(d,f) confirm this.  These results are obtained via full-wave FEM solutions of Maxwell's equations, independent of the approximations of the effective theory.

\begin{figure}
  \centering
  \includegraphics[width=0.48\textwidth]{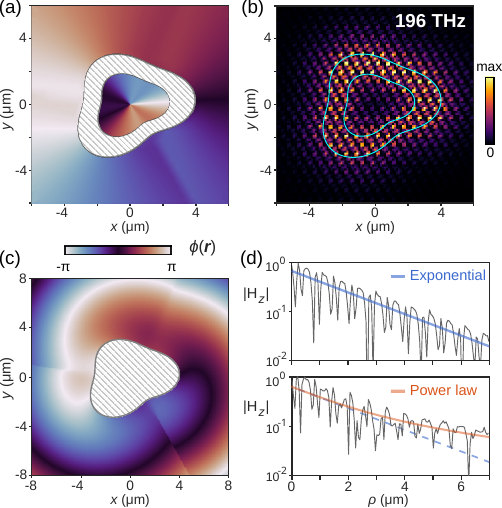}
  \caption{(a) Distribution of $\phi(\mathbf{r})=\arg(\nu s m_2+is m_3)$ for a ribbon cavity bounded by two nested freeform contours. The mass texture points away from the ribbon on both sides.  Note that $\phi$ is undefined in the gapless cavity region. (b) Field profile for the flat-top mode at 196 THz.  Cyan curves mark the cavity boundaries.  (c) Distribution of the rotated mass angle $\phi(\mathbf{r}) = \phi_{0}(\mathbf{r}) + \chi_p(\mathbf{r})$, where $\phi_0(\mathbf{r})$ is based on Eq.~\eqref{eq:masstexture} and $\chi_p$ is an additional rotation designed to yield a flat-top mode with a power law tail.  Here, we take $p = 3$.  (d) Semi-logarithmic plot of normalized flat-top mode profiles in the exterior region, plotted versus $\rho$ (distance from $\partial\Omega$, sampled along the positive $x$ axis).  Without $\chi_p$ (top), the field envelope follows an exponential decay (blue line); with $\chi_p$, it follows a $p = 3$ power law (red curve).  All other PhC parameters are the same as in Fig. 2.}
  \label{fig:ribbon_cavity}
\end{figure}

Since the boundary-matching condition depends only on the local normal, it also applies to cavities with multiple boundaries. As an example, we consider a ribbon cavity enclosed by two nested freeform contours. In each adjoining gapped region, the transverse mass vector points away from the ribbon, following the boundary normal, as shown in Fig.~\ref{fig:ribbon_cavity}(a). In Fig.~\ref{fig:ribbon_cavity}(b), full-wave FEM simulations reveal a mode near 196~THz, with nearly-uniform intensity envelope throughout the ribbon.

The flat-top mode construction scheme also provides interesting opportunities to tailor the exterior field envelope.  So far we have focused on ordinary exponential decay by taking $\Lambda(\mathbf{r}) = \kappa\rho(\mathbf{r})$ with Eq.~\eqref{eq:masstexture}.  As an illustration of an alternative decay profile, we design an exterior mass texture that yields power law decay.  As shown in the Supplemental Materials \cite{SM}, a convenient way to accomplish this is to start from a mass texture for exponential decay, and apply a position-dependent rotation $\chi_p(\mathbf{r})$ to $(m_2,m_3)$, keeping $m_0$ and $D$ fixed and thereby maintaining the same local gap in the exterior.  With an appropriate choice of $\chi_p$, this yields the power law envelope $|\Psi(\rho)| \propto \exp^{-(p/2)\,\mathrm{asinh}(\rho/L)} \overset{\rho \rightarrow \infty}{\sim} \rho^{-p/2}$.  An exemplary mass texture, with $p = 3$, is shown in Fig.~\ref{fig:ribbon_cavity}(c).  Performing FEM simulations on the corresponding photonic structure, using the same structure mappings as before, we find that the flat-top mode indeed acquires a power law tail, as shown in Fig.~\ref{fig:ribbon_cavity}(d).

In conclusion, we have developed a method for forming flat-top modes in bounded PhC cavities without separable geometries or special cavity symmetries.  It uses a local matching condition that continues a uniform interior spinor field into a gapped cladding with a tailored Dirac mass texture, and it works for a wide variety of designs including non-convex [Fig.~\ref{fig:PhC_real}(e,f)] and non-simply-connected freeform cavities [Fig.~\ref{fig:ribbon_cavity}(a,b)].  Note that this mechanism is distinct from the identification of Dirac cones and other conical band-crossings in PhCs as zero-index or epsilon-near-zero (ENZ) effective media \cite{Liberal2017_review, Lobet2023_review, Li2024_review}: such media exhibit diverging propagation wavelengths \cite{Silveirinha2006}, but that is not sufficient to form flat-top modes.  This can be seen from the fact that 2D ENZ cavities generically host constant out-of-plane magnetic fields but \textit{non-uniform} in-plane electric fields \cite{Liberal2016_NC, Liberal2016_SA}.

There is considerable scope for extending this work in different directions.  The design principle can be applied to large-area single-mode PCSELs, promising higher output powers by the suppression of spatial hole burning.  Compared to previous PCSEL designs that used scalar band-edge \cite{Hirose2014, Noda2023} or Dirac-type modes \cite{BravoAbad2012, Chua2014, Contractor2022} with open lateral boundaries, a customizable cavity boundary provides opportunities for engineering near-field or far-field emission patterns, mitigating competing modes, and integrating the lasing area with other on-chip photonic components.  Our scheme can also be modified to use alternative mass matrices (or different effective Hamiltonians) to suit other PhC designs.  It is also applicable to more complex configurations; for example, it can generate flat-top modes in unconnected cavity regions, with the inter-region couplings tailored by varying the mass texture in the cladding.

%% Looking ahead, our work suggests several compelling research directions. One is the exploration of "disconnected" cavities, where long-range, non-local interactions between spatially separated resonators are mediated by symmetry-protected bound states in the continuum (BICs) . The design principle involves intentionally breaking the system's symmetry to transform a perfectly confined BIC into a quasi-BIC, thereby opening a tailored radiation channel that coherently links the distant cavities . Another direction is the meticulous tailoring of exterior evanescent fields to achieve complete crosstalk suppression between adjacent waveguides . This can be realized by engineering anisotropic metamaterials that create "exceptional coupling," a condition where the material's properties cause mutual cancellation of coupling contributions from different field components, theoretically enabling unprecedented device density . Finally, a third avenue is the development of tunable chiral light-matter interactions, where the direction of light propagation is locked to its pseudo-spin, enabling on-chip optical isolators and spin-photon interfaces for quantum information processing .

This work was supported by the Singapore National Research Foundation (NRF) under Competitive Research Program (CRP) Nos.~NRF-CRP23-2019-0005, NRF-CRP23-2019-0007, and NRF-CRP29-2022-0003, and the NRF Investigatorship NRF-NRFI08-2022-0001; the Singapore Ministry of Education Singapore (MOE-T2EP50122-0019); and the Singapore A*STAR Grant No.~A2090b0144.

We are grateful to Baile Zhang for helpful discussions. B.Z. conceived the idea. B.Z. and Y.D.C performed the theoretical derivations and performed the numerical calculations. B.Z. and Y.D.C. wrote the manuscript. L.Y. and Q.J.W. discussed and commented on the manuscript. Q.J.W., and Y.D.C. supervised the project.

\clearpage

\begin{widetext}
\makeatletter 
\renewcommand{\theequation}{S\arabic{equation}}
\makeatother
\setcounter{equation}{0}

\makeatletter 
\renewcommand{\thesection}{S\arabic{section}} 
\setcounter{section}{0}
\setcounter{secnumdepth}{1}

\makeatletter 
\renewcommand{\thefigure}{S\@arabic\c@figure}
\makeatother
\setcounter{figure}{0}

\makeatletter 
\renewcommand{\thetable}{S\@arabic\c@table}
\makeatother
\setcounter{table}{0}

\begin{center}
  {\large \textbf{Supplemental Information for}}\\
  \vskip 0.05in
  {\Large ``Geometry-invariant flat-top modes in photonic Dirac cavities''}\\
  \vskip 0.1in

  Bofeng Zhu, Qiang Wang, Yu Luo, Qi Jie Wang and Y.~D.~Chong
\end{center}

\section{Obstacle to flat-top modes with nondegenerate quadratic bands}
\label{Sec:SI_nogo}

Here, we elaborate on the argument that nondegenerate band-edge photonic crystal (PhC) states, treated within the standard field envelope framework for a homogeneous cavity and gapped cladding, cannot form flat-top modes.

Consider a two-dimensional (2D) PhC with a nondegenerate band extremum at energy $E_c$, with isotropic effective mass $m_c \in \mathbb{R}\backslash0$, within some bounded cavity region $\Omega\subset\mathbb{R}^2$.  We usually work with examples where $\Omega$ is simply connected, but this is not a necessary assumption.  In the effective-mass approximation \cite{Istrate2002}, the fields at energy $E \in \mathbb{R}$ are described by an envelope $f(\bm r)$, which obeys the Schr\"odinger equation (with $\hbar = 1$):
\begin{equation} \label{eq:SI_nogo_bulk}
  -\frac{1}{2m_c}\nabla^2 f =(E-E_c)f, \qquad \bm r \in\Omega.
\end{equation}
We assume $E$ lies in the band or at the band edge, so that the above can be rewritten as
\begin{equation} \label{eq:SI_nogo_bulk2}
  \nabla^2f =-k_c^2f, \;\;\; k_c^2 \equiv 2m_c(E-E_c) \in \mathbb{R}^+_0.
\end{equation}
For $m_c > 0$ we need $E \ge E_c$ (above the band minimum), and for $m_c < 0$ we need $E \le E_c$ (below the band maximum).

Let the exterior or cladding region $\Omega_{\textrm{ext}}$ (the complement of $\Omega$) be occupied by a medium with band edge $E_{\mathrm{ext}}$ and nonzero effective mass $m_{\mathrm{ext}}$, with $E$ lying in its gap:
\begin{equation}\label{eq:SI_nogo_ext}
  -\frac{1}{2}\nabla \cdot \left( m_{\mathrm{ext}}^{-1} \nabla f\right)
  =(E-E_{\mathrm{ext}})f,
  \qquad \bm r\in \Omega_{\textrm{ext}}.
\end{equation}
We can allow $m_{\textrm{ext}}$ and/or $E_{\textrm{ext}}$ to vary with position, so long as the exterior medium remains gapped throughout.  For now, let us choose the positive-mass case, for which the gap condition is
\begin{equation} \label{eq:SI_extgap}
  m_{\mathrm{ext}}(\mathbf{r})> 0, \;
  E-E_{\mathrm{ext}}(\mathbf{r}) < 0, \;\;\;\bm r\in \Omega_{\textrm{ext}}.
\end{equation}
If $m_{\mathrm{ext}}$ is constant, then Eq.~\eqref{eq:SI_nogo_ext} reduces to
$\nabla^2f =\kappa^2f$ where $\kappa = \sqrt{2m_{\mathrm{ext}}(E_{\mathrm{ext}} - E)} \in \mathbb{R}^+$ is the usual decay constant; i.e., the envelope contains an evanescent factor $\sim e^{-\kappa\rho}$ at large distances $\rho$.

Across the boundary $\partial\Omega$, the envelope and its normal flux are continuous \cite{Istrate2002}:
\begin{equation}\label{eq:SI_nogo_matching}
f\big|_{\Omega}=f\big|_{\Omega_{\textrm{ext}}},\qquad
\frac{1}{m_c}\partial_n f\big|_{\Omega}
=\frac{1}{m_{\mathrm{ext}}}\partial_n f\big|_{\Omega_{\textrm{ext}}},
\end{equation}
where $\partial_n$ denotes the normal derivative.

Now suppose we have a flat-top mode, with constant envelope $f(\bm r)=f_c \neq 0$ for all $\bm r\in\Omega$.  According to Eq.~\eqref{eq:SI_nogo_bulk}, this holds if and only if we operate at the band-edge of the cavity ($E=E_c$).  Furthermore, the normal derivative vanishes on the interior side of $\partial\Omega$, so the second equation in \eqref{eq:SI_nogo_matching} implies that $\partial_nf=0$ on the exterior side.  Thus, the exterior solution must satisfy Dirichlet and Neumann data simultaneously:
\begin{equation}\label{eq:SI_nogo_Neumann}
f=f_c,\;\;\partial_nf=0\;\;\; \text{on}~\partial\Omega.
\end{equation}
But no nonzero decaying exterior solution can meet both conditions.  To see why, use Green's first identity as follows:
\begin{equation}\label{eq:SI_nogo_green}
  \int_{\,\Omega_{\textrm{ext}}}
  m_{\mathrm{ext}}^{-1} \; |\nabla f|^2 \;d^2r
  + \int_{\,\Omega_{\textrm{ext}}}\; f^*\,\nabla \cdot \left(m_{\mathrm{ext}}^{-1} \nabla f\right)\,d^2r =
  \oint_{\partial\Omega}\; \big(f^*\big)\big(m_{\mathrm{ext}}^{-1} \,\partial_n f\big)\,d\ell
\end{equation}
Here, $d\ell$ is the boundary element and the normal points out of $\Omega_{\textrm{ext}}$ (i.e., into the cavity).  The boundary integral on the right vanishes by Eq.~\eqref{eq:SI_nogo_Neumann} (the corresponding boundary term at infinity vanishes since the mode decays to zero).  Plugging in Eq.~\eqref{eq:SI_nogo_ext} on the right side, we obtain
\begin{equation}\label{eq:SI_nogo_identity}
  \int_{\,\Omega_{\textrm{ext}}}\; m_{\mathrm{ext}}^{-1}\, |\nabla f|^2\,d^2r
  + 2 \int_{\,\Omega_{\textrm{ext}}}\; (E_{\textrm{ext}} - E) \, |f|^2\,d^2r=0.
\end{equation}
By Eq.~\eqref{eq:SI_extgap}, both integrands are nonnegative, so $f = 0$ everywhere in $\Omega_{\textrm{ext}}$.  Continuity at $\partial\Omega$ then implies that $f_c=0$, contradicting $f_c\neq0$.  If instead of Eq.~\eqref{eq:SI_extgap} we choose $m_{\mathrm{ext}} < 0$, we must also set $E - E_{\textrm{ext}} > 0$; then both integrands in \eqref{eq:SI_nogo_identity} are negative, and we reach the same conclusion.  Thus, no nontrivial flat-top solution exists.

This proof generalizes, with little change, to an anisotropic band described by a tensor mass field.  The key requirement that the mass be positive or negative throughout the exterior is replaced by the requirement that the mass tensor be positive- or negative-definite, leading to a variant of \eqref{eq:SI_nogo_identity} that yields the same conclusions.

\section{Flat-top mode construction in 2D continuum Dirac theory}\label{Sec:SI_2D}

\noindent
In this section, we provide details of how to set up a flat-top mode for the continuum Dirac theory by tailoring the mass texture in the exterior medium, leading to Eq.~(4) of the main text.

We work with the 2D Dirac-type time-independent Schr\"odinger equation
\begin{equation} \label{eq:SI_schrodinger}
  \left[-i\left(\sigma_x \frac{\partial}{\partial x}
    + \sigma_z \frac{\partial}{\partial y}\right) \tau_z
  + m_1(\textbf{r}) \tau_x
  + m_2(\textbf{r}) \tau_y
  + m_3(\textbf{r})\sigma_y \tau_z
  + D(\textbf{r}) \right] \Psi(\mathbf{r}) = E \Psi(\mathbf{r}),
\end{equation}
where $\sigma_{x,y,z}$ and $\tau_{x,y,z}$ are the usual Pauli matrices (with their tensor product written in the order $\sigma\otimes\tau$), $\Psi(\mathbf{r})$ is a four-component eigenfunction, and $E$ is the corresponding energy eigenvalue.

Let us first consider the cavity region $\Omega \subset \mathbb{R}^2$.  Here, we assume $m_1 = m_c$ (a constant), and $m_2 = m_3 = D = 0$.  Take the in-cavity ansatz
\begin{equation} \label{eq:SI_ansatz}
  \Psi^c_{s\nu} = A |s\rangle |\nu\rangle,
\end{equation}
where $\sigma_x|s\rangle = s|s\rangle$ and $\tau_x|\nu\rangle = \nu|\nu\rangle$.  Plugging this into \eqref{eq:SI_schrodinger} gives, simply,
\begin{equation} \label{eq:SI_incavity}
  m_1 \tau_x |s\rangle |\nu\rangle = \nu m_c |s\rangle |\nu\rangle.
\end{equation}
Hence, this is a spatially uniform energy eigenfunction with energy $E_\nu = \nu m_c$.

Next, consider the exterior region $\Omega_{\textrm{ext}}$.  Here, we assume $\{m_1,m_2,m_3\}$ can vary with position, but we will set $D$ to a constant.  Take the fixed-spinor ansatz
\begin{equation} \label{eq:SI_ansatz_ext}
  \Psi^{\mathrm{ext}}_{s\nu}(\mathbf{r})
  = A\exp[-\Lambda(\mathbf{r})] |s\rangle|\nu\rangle,
\end{equation}
where $A$ is the \textit{same} normalization constant as in Eq.~\eqref{eq:SI_ansatz}, and $\Lambda(\mathbf{r})$ is a differentiable function.  We are free to choose $\Lambda(\mathbf{r})$ subject to two constraints: (i) $\Lambda(\mathbf{r}) = 0$ for $\mathbf{r} \in \partial\Omega$ (the boundary of $\Omega$), so that the wavefunction continuously matches the interior solution \eqref{eq:SI_ansatz}, and (ii) $\mathrm{Re}[\Lambda(\mathbf{r})]$ grows sufficiently rapidly as $\mathrm{r}$ goes to infinity, so that the overall eigenfunction is normalizable.  If $\Omega_{\textrm{ext}}$ consists of several disconnected regions (e.g., Fig.~3(a,b) of the main text, whereby it includes an interior hole), then condition (ii) only applies to the part that extends to infinity.  Plugging this exterior ansatz into Eq.~\eqref{eq:SI_schrodinger} gives
\begin{align}
  \left[-i\left(\sigma_x \frac{\partial}{\partial x}
    + \sigma_z \frac{\partial}{\partial y}\right) \tau_z
  + m_1(\textbf{r}) \tau_x
  + m_2(\textbf{r}) \tau_y
  + m_3(\textbf{r})\sigma_y \tau_z
  + D \right] e^{-\Lambda(\mathbf{r})} |s\rangle\nu\rangle
  &= E e^{-\Lambda(\mathbf{r})} |s\rangle\nu\rangle \\
  \Rightarrow\;\;
  i s \partial_x\Lambda |s\rangle  \tau_z |\nu\rangle
  + i \partial_y\Lambda \sigma_z |s\rangle  \tau_z |\nu\rangle
  + \nu m_1(\textbf{r}) |s\rangle |\nu\rangle
  + m_2(\textbf{r}) |s\rangle  \tau_y |\nu\rangle
  \qquad\quad & \nonumber\\
  + m_3(\textbf{r}) \sigma_y |s\rangle  \tau_z |\nu\rangle
  + D |s\rangle|\nu\rangle
  &= E |s\rangle |\nu\rangle. \label{eq:SI_extplug}
\end{align}
In the standard Pauli representation,
\begin{equation}
  |s\rangle = \frac{1}{\sqrt{2}} \begin{pmatrix}1\\s \end{pmatrix}
  \;\;\Rightarrow\;\;
  \left\{
  \begin{aligned}
    \sigma_y |s\rangle &= -is |-s\rangle, \\
    \sigma_z |s\rangle &= |-s\rangle.
  \end{aligned}\right.
\end{equation}
Thus, Eq.~\eqref{eq:SI_extplug} reduces further to
\begin{equation}
  i s \partial_x\Lambda |s\rangle |-\!\nu\rangle
  + i \partial_y\Lambda |-\!s\rangle |-\!\nu\rangle
  + \nu m_1(\textbf{r}) |s\rangle |\nu\rangle
  -i \nu m_2(\textbf{r}) |s\rangle  |-\nu\rangle
  -i s m_3(\textbf{r}) |-s\rangle |-\!\nu\rangle
  + D |s\rangle|\nu\rangle
  = E |s\rangle |\nu\rangle  
\end{equation}
This vector equation involves into three orthogonal basis vectors: $|s\rangle|\nu\rangle$, $|s\rangle|-\nu\rangle$, and $|-s\rangle|-\nu\rangle$.  Projecting onto each of these channels in turn, we obtain
\begin{equation} \label{eq:SI_extconditions}
  \begin{aligned}
    \nu m_1(\textbf{r}) + D &= E, \\
    s \, \partial_x\Lambda - \nu m_2(\textbf{r}) &= 0, \\
    \partial_y\Lambda - s m_3(\textbf{r}) &= 0.
  \end{aligned}
\end{equation}
After matching $E$ to the in-cavity energy \eqref{eq:SI_incavity}, we arrive at Eq.~(4) of the main text.  Note that the first equation in \eqref{eq:SI_extconditions} implies $m_1$ must be uniform, while the second and third equations describe a simple relation between $\Lambda$ and the $(m_2,m_3)$ mass texture:
\begin{equation}
  \nabla\Lambda = \begin{pmatrix} s\nu m_2(\mathbf{r}) \\
    sm_3(\mathbf{r})
  \end{pmatrix}.
\end{equation}
Combining this with the first equation in \eqref{eq:SI_extconditions} yields
\begin{equation}
  |\nabla\Lambda|^2 = m_2^2 + m_3^2
  = |\mathbf{m}_{\textrm{ext}}(\mathbf{r})|^2 - (E - D)^2,
\end{equation}
where $|\mathbf{m}_{\textrm{ext}}(\mathbf{r})|$ is the local value of the Dirac mass at $\mathbf{r} \in \Omega_{\textrm{ext}}$.  Hence, we require
\begin{equation}
  |\mathbf{m}_{\textrm{ext}}(\mathbf{r})| \ge |E - D|,\quad
  \textbf{r} \in \Omega_{\textrm{ext}}.
\end{equation}
This is the equivalent of the gap condition discussed in the previous section [e.g., Eq.~\eqref{eq:SI_extgap}]: i.e., $E$ must lie in the gap throughout the entire exterior medium.

In several of the examples in the main text, we use the following $\Lambda(\mathbf{r})$ in the exterior region extending to infinity:
\begin{equation} \label{eq:SI_dist_lambda}
  \Lambda(\mathbf{r}) = \kappa \rho(\mathbf{r}).
\end{equation}
Here, $\rho(\mathbf{r})$ denotes the minimum distance from $\mathbf{r}$ to the cavity boundary $\partial\Omega$.  This is a convenient choice because it transparently yields exponential decay with decay constant $\kappa$. For nonconvex cavities, \(\rho(\mathbf r)\) is generally nondifferentiable on the exterior medial axis, leading to finite discontinuities in the prescribed mass texture. These discontinuities do not invalidate the construction: \(\Lambda\) remains continuous and the Dirac equation is satisfied almost everywhere (equivalently, in the weak sense). If a smooth mass texture is desired, \(\rho\) may instead be replaced by a differentiable approximation.

%% For a ribbon-shaped connected cavity, $\Lambda=0$ must hold on both its inner and outer boundaries, with gradients directed into their respective adjacent exterior regions. One subtlety arises in a bounded hole: if a smooth $\Lambda$ vanishes on the hole boundary and is positive somewhere inside, it attains an interior maximum, at which $\nabla\Lambda=0$. Equation~\eqref{eq:SI_2D_gapmargin} then places the target energy at the \emph{local} band edge at that point. Thus, normal matching on both ribbon boundaries is possible, but a globally smooth fixed-spinor continuation cannot maintain a strictly positive gap margin at every point of a bounded hole under these assumptions. The mass magnitude $m_0$ may nevertheless remain finite. This qualification is relevant when interpreting idealized nested-shell fields in finite photonic structures.

\section{1D flat-top solution}\label{Sec:SI_1D}

\begin{figure}
   \centering
   \includegraphics[width=0.75\textwidth]{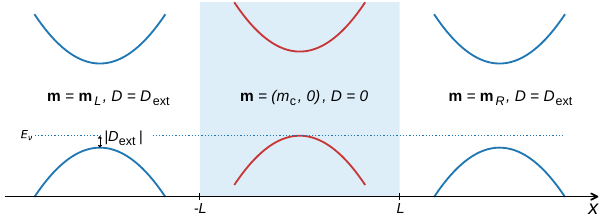}
   \caption{Flat-top cavity mode construction in 1D space.  The cavity region is $|x| < L$, and the parameters in each region are given by Eq.~\eqref{eq:SI_1dparms}.  Here, we show the case where the flat-top mode uses the lower band-edge, $\nu = -1$.}
   \label{fig:1D_schematic}
\end{figure}

\noindent
To further illustrate how the flat-top mode emerges, we present a stripped-down version in 1D space.  Assuming none of the fields vary with $y$, we can set $m_3 = 0$ everywhere [Eq.~\eqref{eq:SI_extconditions}], and reduce the 2D Dirac equation \eqref{eq:SI_schrodinger} to
\begin{equation} \label{eq:SI_schrodinger_1d}
  \left[-i\sigma_x \tau_z \frac{\partial}{\partial x}
  + m_1(x) \tau_x
  + m_2(x) \tau_y
  + D(x) \right] \Psi(x) = E \Psi(x).
\end{equation}
As shown in Fig.~\ref{fig:1D_schematic}, let the cavity consist of the interval $-L<x<L$, with the parameters in each region set to:
\begin{align} \label{eq:SI_1dparms}
  \begin{aligned}
    D &= D_{\mathrm{ext}}, \;\;&
    \mathbf{m} &= \mathbf{m}_L,
    & x &< -L \\
    D &= 0, \;\;& \mathbf{m} &= \begin{pmatrix} m_c \\ 0 \end{pmatrix},
    & -L &< x < L \\
    D &= D_{\mathrm{ext}}, \;\;&
    \mathbf{m} &= \mathbf{m}_R,
    & x &> L.
  \end{aligned}
\end{align}
Let us target $\Lambda(x) = \kappa |x|$, so that $\partial_x\Lambda = \kappa \, \textrm{sgn}(x)$.  Referring to Eq.~\eqref{eq:SI_extconditions}, we set
\begin{equation}
  \textbf{m}_L =
  \nu \begin{pmatrix} E-D \\ -s \kappa \end{pmatrix},
  \qquad
  \textbf{m}_R = \nu \begin{pmatrix} E-D \\ s \kappa \end{pmatrix}.
\end{equation}
This should yield a fixed-spinor flat-top solution
\begin{equation} \label{eq:SI_1dsol}
  \Psi(x) = A |s\rangle|\nu\rangle \times
  \begin{cases}
    1, & |x| \le L, \\
    e^{-\kappa(|x|-L)}, & |x| > L,
  \end{cases} \qquad
  E = \nu m_c.
\end{equation}
The wavefunction is evidently continuous at the boundaries $x = \pm L$, and normalizable since it decays exponentially as $|x| \rightarrow \infty$.  In the bulk, Eq.~\eqref{eq:SI_1dsol} solves \eqref{eq:SI_schrodinger_1d} with $E = \nu m_c$.  In the right-hand exterior region $x > L$,
\begin{align}
  \left[-i\sigma_x \tau_z \frac{\partial}{\partial x}
    + \nu (\nu m_c - D) \tau_x
    + \nu s \kappa \tau_y
    + D \right] e^{-\kappa x} |s\rangle|\nu\rangle
  &=
  \Big(i s  \kappa \tau_z
    + \nu m_c - D
    + \nu s \kappa \tau_y
    + D \Big) e^{-\kappa x} |s\rangle|\nu\rangle \\
  &=
  \Big(\nu m_c
    + s\kappa (i \tau_z + \nu  \tau_y)
 \Big) e^{-\kappa x} |s\rangle|\nu\rangle \label{eq:SI_extcheck1d}
\end{align}
In the Pauli representation,
\begin{align}
  \left(i \tau_z \pm \tau_y\right) |\pm\rangle =
  \begin{pmatrix}
    i & \mp i \\
    \pm i& -i
  \end{pmatrix} \frac{1}{\sqrt{2}} \begin{pmatrix}1 \\ \pm 1
  \end{pmatrix} = 0.
\end{align}
Hence, Eq.~\eqref{eq:SI_extcheck1d} solves the Dirac equation \eqref{eq:SI_schrodinger_1d} in the $x > L$ region.  The same holds for the $x < -L$ region.  QED.

%% The exact reduced 1D profile is
%% \begin{equation}\label{eq:SI_1D_Profile}
%% \chi(x)=A\vert \nu \rangle_\tau
%% \begin{cases}
%% e^{\kappa(x+L)},&x<-L,\\
%% 1,&-L\le x\le L,\\
%% e^{-\kappa(x-L)},&x>L,
%% \end{cases}
%% \qquad E=E_\nu.
%% \end{equation}
%% The opposite mass phases are therefore one and the same 2D spinor-impedance condition evaluated at two oppositely oriented normals. This reduction can be used to describe a 1D cavity, or a strip waveguide uniform along $y$.

\section{Finite-element simulations for the continuum model}
\label{si:num_pde}

To numerically solve the continuum Dirac equation \eqref{eq:SI_schrodinger}, we use the finite-element method (FEM) implemented via the Weak Form PDE interface in COMSOL Multiphysics.  For convenience, we perform a constant unitary transformation $U=e^{i\pi\sigma_x/4}$ on the Hamiltonian, so that the transformed Hamiltonian becomes
\begin{equation} \label{eq:SI_pde_Ham}
H_{\mathrm C}=-iv(\sigma_x\partial_x+\sigma_y\partial_y)\tau_z+m_1\tau_x+m_2\tau_y+\widetilde m_3\sigma_z\tau_z+DI_4,
\end{equation}
where $\widetilde m_3=-m_3$.  Note that the Dirac velocity is set to $v=1$ throughout. The unitary transformation preserves the eigenenergy spectrum and spatial probability density. The $\sigma$ and $\tau$ matrices act on two independent two-level subspaces. For the explicit matrix representation below, we order the spinor components as $(|\tau_+,\sigma_+\rangle,|\tau_+,\sigma_-\rangle,|\tau_-,\sigma_+\rangle,|\tau_-,\sigma_-\rangle)$. Writing the four-component spinor as $\Psi=(\psi_1,\psi_2,\psi_3,\psi_4)^\mathrm{T}$, the Dirac equation takes the form
\begin{equation} \label{eq:Jackiw-Rossi}
 \begin{bmatrix}
 D+\widetilde m_3 & -i \partial_x - \partial_y & m_1-im_2 & 0 \\ 
 -i \partial_x + \partial_y & D - \widetilde m_3 & 0 & m_1-im_2 \\
 m_1+im_2 & 0 & D - \widetilde m_3 & i\partial_x + \partial_y \\
 0 & m_1+im_2 & i\partial_x - \partial_y & D + \widetilde m_3 \\
 \end{bmatrix}
 \begin{bmatrix}
   \psi_1 \\ \psi_2 \\ \psi_3  \\ \psi_4
 \end{bmatrix}
 = E \begin{bmatrix}
   \psi_1 \\ \psi_2 \\ \psi_3  \\ \psi_4
 \end{bmatrix},
\end{equation}
where $E$ is the energy eigenvalue.  To convert this to weak form, we multiply each component of this equation with test functions $\phi_{1,2,3,4}$, and integrate over some area $\Omega$:
\begin{align} \label{eq:weak1}
\int_{\Omega} \phi_1 \cdot \big[(-iv\partial_x - v\partial_y )\psi_2 + (m_1 - im_2) \psi_3 + (D + \widetilde m_3) \psi_1\big] \; d^2r &= E \int_{\Omega}  \phi_1 \cdot \psi_1 \; d^2r \\
\int_{\Omega} \phi_2 \cdot \big[(-iv\partial_x + v\partial_y)\psi_1 + (m_1 - im_2) \psi_4 + (D - \widetilde m_3) \psi_2\big] \; d^2r &= E \int_{\Omega}  \phi_2 \cdot \psi_2 \; d^2r \\
\int_{\Omega} \phi_3 \cdot \big[(m_1 + im_2) \psi_1 + (iv\partial_x + v\partial_y) \psi_4 + (D - \widetilde m_3) \psi_3\big] \; d^2r &= E \int_{\Omega} \phi_3 \cdot \psi_3 \;d^2r\\
\int_{\Omega} \phi_4 \cdot \big[(m_1 + im_2) \psi_2 + (iv\partial_x - v\partial_y)\psi_3 + (D + \widetilde m_3) \psi_4\big] \; d^2r &= E \int_{\Omega} \phi_4 \cdot \psi_4 \;d^2r.
\label{eq:weak4}
\end{align}
We then apply integration by parts to the derivative terms on the left side of each equation.  For example, for the first term in the left hand side of \eqref{eq:weak1}, we have
\begin{align}\label{eq:17}
  \int_{\Omega} \phi_1 \cdot (-i v\partial_x \psi_2) \, d^2r
  = i v\int_{\Omega} (\partial_x \phi_1) \cdot \psi_2 \, d^2r
  - i v\oint_{\partial\Omega} \left(\phi_1 \cdot \psi_2\right) n_x \; d\ell,
\end{align}
where $\Omega$ and $\partial \Omega$ are the domain and its boundary, $n_x$ is the $x$-component of outward normal vector on $\partial \Omega$, and $d\ell$ is the boundary element.  The first term on the right of \eqref{eq:17} enters into our desired weak form of the PDE.  The second term is a boundary term that is eliminated in the usual way (e.g., by imposing Dirichlet conditions on distant boundaries).  Carrying out this procedure for all the terms in \eqref{eq:weak1}--\eqref{eq:weak4}, we obtain
\begin{align}\label{eq:8}
\int_{\Omega}  \big[i v(\partial_x \phi_1) \psi_2 +  v(\partial_y \phi_1) \psi_2 + (m_1 - im_2) \phi_1 \psi_3 + 
(D + \widetilde m_3 - E) \phi_1 \psi_1 \big] d^2r &= 0 \\
\int_{\Omega}  \big[i v(\partial_x \phi_2) \psi_1 -  v(\partial_y \phi_2) \psi_1 + (m_1 - im_2) \phi_2 \psi_4 + (D - \widetilde m_3 - E) \phi_2 \psi_2 \big] d^2r &= 0 \\
\int_{\Omega}  \big[- iv (\partial_x \phi_3) \psi_4 - v (\partial_y \phi_3) \psi_4 + (m_1 + im_2) \phi_3 \psi_1 + (D - \widetilde m_3 - E) \phi_3 \psi_3 \big] d^2r &= 0 \\ 
\int_{\Omega}  \big[- iv (\partial_x \phi_4) \psi_3 + v (\partial_y \phi_4) \psi_3 + (m_1 + im_2) \phi_4 \psi_2 + (D + \widetilde m_3 - E) \phi_4 \psi_4 \big] d^2r &= 0
\end{align}
These weak expressions are entered directly into the FEM solver.  The numerical solutions are calculated using Dirichlet boundary conditions, $\psi_{1,2,3,4}=0$, at the edges of the computational cell, far from the plotted region.

\begin{figure}
   \centering
   \includegraphics[width=\textwidth]{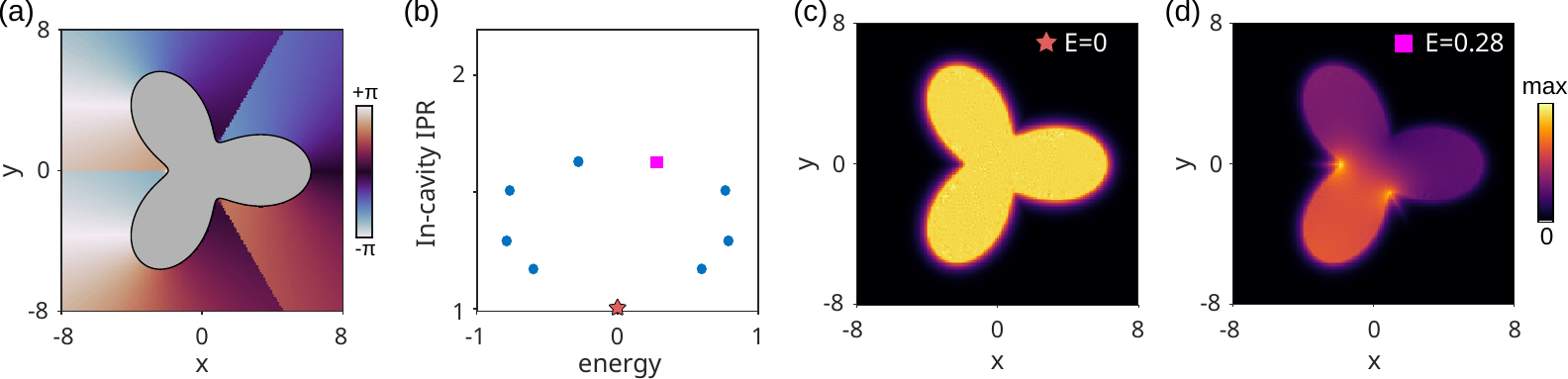}
   \caption{Continuum flat-top mode in a gapless three-lobed cavity. (a) Spatial distribution of $\phi(\mathbf r)=\arg[vsm_2(\mathbf r)+i s m_3(\mathbf r)]$. This phase is undefined in the cavity region (gray). (b) Normalized in-cavity IPR versus energy for the cavity modes. (c,d) Intensity profiles of the flat-top zero-energy mode and higher-order mode, corresponding to the star and square in (b) respectively. Other parameters are the same as Fig.~1(e-f) of the main text.}
   \label{fig:gapless_three_lobe}
\end{figure}

As an additional demonstration of the FEM solver, Fig.~\ref{fig:gapless_three_lobe} presents the continuum solutions for a three-lobed cavity corresponding to the PhC realization shown in Fig.~2(e,f) of the main text.  To match the PhC example, we choose the cavity region to be gapless, with $m_1 = D = 0$, and target $\nu=-1$ and $s=+1$.  In the gapless regime, the two $\tau_x$ sectors labeled by $\nu=\pm1$ become degenerate at $E=0$, so $\nu$ denotes the eigenvalue of the chosen constant spinor rather than a distinct upper or lower band edge.  The exterior parameters are chosen using the $\Lambda = \kappa \rho(\mathbf{r})$ prescription; due to the nonconvex shape of the cavity, this produces discontinuities in the exterior $\mathbf{m}$ field, as shown in Fig.~\ref{fig:gapless_three_lobe}(a), but this does not invalidate the construction.  The eigenmode energies and in-cavity IPR values are plotted in Fig.~\ref{fig:gapless_three_lobe}(b), and we see that there is a single cavity mode at $E=0$.  The intensity profile of flat-top mode is plotted in Fig.~\ref{fig:gapless_three_lobe}(c), and a representative non-flat-top mode  is plotted in Fig.~\ref{fig:gapless_three_lobe}(d).

\section{Photonic crystal structure design}
\label{Sec:SI_PhC_mapping}

\noindent
As described in the main text, we realize the 2D four-band Dirac model \eqref{eq:SI_schrodinger} as the long-wavelength limit a hexagonal-lattice PhC comprising triangular air holes in a dielectric medium ($n = 3.4$), operating in the transverse electric (TE) polarization.  As shown in Fig.~2(a) of the main text, the PhC is subject to two kinds of modulations:

\begin{itemize}
\item A Kekul\'e modulation, parameterized by the triangle displacements' amplitude $d\geq0$ and orientation angle $\phi_K$ (taken relative to the radial direction from the center of the triangle to the center of unit cell).  This controls the Dirac masses $m_1$ and $m_2$ \cite{Gao2020_DV}.

\item Side-detuning of two $C_3$-related triangular-hole sets, according to
\begin{equation}\label{eq:SI_sides_def}
 s_A=s_{0,\mathrm{ext}}+\frac{\delta_s}{2},\qquad
 s_B=s_{0,\mathrm{ext}}-\frac{\delta_s}{2}.
\end{equation}
In our chosen examples, $s_{0,\mathrm{ext}}=0.544a$, whereas inside the cavity we take $s_{0,c}=0.550a$.  A nonzero $\delta_s$ breaks the equivalence between the two triangular-hole sets, producing a sublattice-odd perturbation represented by $\sigma_y\tau_z$, and thereby controls the third Dirac mass $m_3$.
\end{itemize}

We map these modulations to the Dirac masses by
\begin{equation}\label{eq:SI_phc_mass_map}
 \begin{aligned}
 m_1+i m_2&\simeq g_K d\,e^{i\phi_K},\\
 m_3&\simeq g_s\,\delta_s,
 \end{aligned}
\end{equation}
where $g_K$ and $g_s$ ($g_K,g_s>0$) are calibration coefficients. The corresponding mass matrices mutually anticommute and open a joint Dirac gap at $\Gamma$,
\begin{equation}\label{eq:SI_phc_edges}
 E_\pm(\Gamma)=D\pm\sqrt{m_1^2+m_2^2+m_3^2}.
\end{equation}
We calibrate the two geometric modulations independently from the bulk bandstructures at $\Gamma$. With $\delta_s=0$, the half-gap determines the magnitude of the Kekulé-induced mass $|g_Kd|$, whereas setting $d=0$ gives the side-detuning-induced mass $|g_s\delta_s|$. We choose $d^{(0)}=0.066a$ and $\delta_s^{(0)}=0.16a$, and then calibrate $g_K, g_s$ so that $|g_K|d^{(0)}\simeq |g_s|\delta_s^{(0)}$.

\begin{figure}
   \centering
   \includegraphics[width=0.5\textwidth]{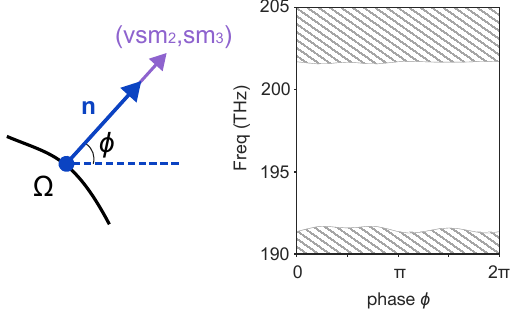}
   \caption{Exterior bulk band edges as a function of the prescribed boundary-normal angle $\phi$, with shaded regions indicating the bulk bands. The inset illustrates the alignment of the transformed transverse mass vector $(\nu s m_2,s m_3)$ with the local outward normal. Other parameters are the same as Fig.~2 of main text.}
   \label{fig:m2_m3_gap}
\end{figure}

To validate this mapping, we vary the normal orientation angle $\phi \in [0,2\pi]$ (corresponding to different orientations of $\nabla\Lambda$ in the exterior region), and calculate the PhC spectrum for each $\phi$.  As shown in Fig.~\ref{fig:m2_m3_gap}, the band-gap is nearly constant, which by Eq.~\eqref{eq:SI_phc_edges} indicates that we have mapped to a family of continuum descriptions with fixed $|\mathbf{m}|$.

To generate non-uniform mass textures, we discretize the intended $\Lambda(\mathbf{r})$ to the center of each supercell, and apply the modulations prescribed by that $\Lambda$ to the structure of the entire supercell.

\section{Control of exterior decay by Dirac-mass rotation}
\label{Sec:tail_control}
\noindent
We show that the exterior decay can be tuned by rotating the transverse Dirac masses while keeping their magnitude fixed. We consider the zero-energy mode with $m_1=D=0$, $\nu=-1$, and $s=+1$, as in the photonic-crystal realizations.

Let $\rho(\mathbf r)$ be the outward distance from the cavity boundary, $\mathbf n=\nabla\rho$, and $\mathbf t=(-n_y,n_x)$. We generalize the fixed-spinor ansatz in Eq.~(\ref{eq:SI_ansatz_ext}) of Sec.~\ref{Sec:SI_2D} to
\begin{equation}
\Psi_{\mathrm{ext}}(\mathbf r)=
A e^{-\Lambda(\rho)}
e^{-i\eta(\rho)\sigma_y}
|+\rangle_\sigma|-\rangle_\tau,
\qquad \kappa(\rho)=\Lambda'(\rho).
\end{equation}

Here, $\kappa$ is the local amplitude-decay rate, and $\eta$ describes the additional spinor rotation. Substituting into the Dirac equation yields
\begin{equation}
\begin{pmatrix}
\nu m_2\\m_3
\end{pmatrix}
=vR(2\eta)
\left[\kappa\mathbf n-\eta'\mathbf t\right],
\end{equation}
where $R$ is the two-dimensional rotation matrix and $v=1$ is the Dirac velocity. Consequently,
\begin{equation}
m_2^2+m_3^2 = v^2(\kappa^2+\eta'^2)=m_0^2.
\end{equation}

Unlike the fixed-spinor case, the decay rate $\kappa$ is no longer determined solely by \(m_0\). Part of the mass contribution is balanced by the spatial spinor rotation \(\eta'\), allowing slower attenuation at fixed mass magnitude. We define $\chi(\rho)$ as the additional rotation of the transverse mass vector relative to the local outward normal,
\begin{equation}
\nu m_2+im_3=m_0e^{i[\phi+\chi(\rho)]},
\end{equation}
where $\phi=\arg(n_x+in_y)$, for the chosen $s=+1$. Defining $\beta=2\eta-\chi$, we obtain
\begin{equation}
\kappa=\frac{m_0}{v}\cos\beta,
\qquad
\eta'=\frac{m_0}{v}\sin\beta.
\end{equation}

To construct an algebraic tail, choose $\beta(\rho)=\tan^{-1}(\rho/L)$. Integrating with $\eta(0)=0$ gives the required mass rotation
\begin{equation}
\chi_p(\rho) =p\left[\sqrt{1+(\rho/L)^2}-1\right] -\tan^{-1}(\rho/L), \quad p =\frac{2m_0L}{v}.
\end{equation}

The resulting field amplitude follows
\begin{equation}
\frac{|\Psi(\rho)|}{|\Psi(0)|}
=\exp\left[-(p/2)\,\operatorname{asinh}(\rho/L)\right]
\underset{\rho\gg L}{\sim}
\left(\frac{2\rho}{L}\right)^{-p/2}.
\end{equation}

At the boundary, $\chi_p(0)=\eta(0)=0$, preserving the original matching condition and the uniform interior spinor. In the exterior region, the field amplitude exhibits a power-law decay at large distances, with exponent \(p/2\). The exponential profile is recovered in the limit \(p\to\infty\), keeping \(m_0/v\) fixed. For an unbounded two-dimensional exterior, square-integrability additionally requires $p>2$. In the main text we choose $p=3$.

\clearpage
\end{widetext}

\end{document}